\pdfoutput=1
\documentclass[conference]{IEEEtran}
\IEEEoverridecommandlockouts
\usepackage{cite}
\usepackage{amsmath,amssymb,amsfonts}
\usepackage{graphicx}
\usepackage{booktabs}
\usepackage{array}
\usepackage{textcomp}
\usepackage{xcolor}
\usepackage{url}
\usepackage[hidelinks]{hyperref}
\usepackage{eso-pic}
\newcommand{\paperdoi}{to appear}           

\begin{document}

\title{When a Real PMID Is Not Evidence: A Three-Level Evaluation of Biomedical LLM Citations}

\author{\IEEEauthorblockN{Ye Ye}
\IEEEauthorblockA{\textit{Independent Researcher}\\
New York, NY, USA\\
Email: yy4820@nyu.edu}}

\AddToShipoutPictureBG*{%
  \AtPageLowerLeft{%
    \put(\LenToUnit{0.5\paperwidth},\LenToUnit{0.42in}){%
      \makebox[0pt][c]{\parbox{0.86\paperwidth}{\centering\scriptsize
          Accepted to the LLMBDA Workshop at the 2026 IEEE International Conference on Bioinformatics and Biomedicine (BIBM). Author's accepted manuscript; DOI: \paperdoi.\\[2pt]
        \copyright~2026 IEEE. Personal use of this material is permitted. Permission from IEEE must be obtained for all other uses, in any current or future media, including reprinting/republishing this material for advertising or promotional purposes, creating new collective works, for resale or redistribution to servers or lists, or reuse of any copyrighted component of this work in other works.}}}}}
\maketitle

\begin{abstract}
Large language models (LLMs) are increasingly used to search, summarize, and synthesize the biomedical literature, usually with references attached to the answer. A resolvable PubMed identifier (PMID), however, does not establish that the cited paper is evidence for the claim. We separate citation quality into three questions: whether the cited record exists (L0), whether it overlaps topically with the claim (L1), and whether it supports the claim (L2). We implement these checks in BioCite-3 and apply them to SciFact and to a controlled set of PubMed gene/drug--disease claims. On 456 SciFact SUPPORT claims, lexical retrieval always returns a real abstract, and one that passes the topical-overlap check for 93.0\% of claims, yet it retrieves the expert-labeled supporting abstract for only 70.4\%. For CONTRADICT claims, the gold cited abstract is real and topically overlapping but refutes the claim in 97.9\% of cases. In an error analysis of \texttt{gpt-4o-mini} on 110 PubMed claims, verdicts were mostly correct and every supported claim received a resolvable PMID, but none of the 138 PMIDs the model emitted was paired with its actual PubMed title.
\end{abstract}


\section{Introduction}

LLM assistants are now routinely asked to answer biomedical questions ``with references,'' to draft literature summaries, and to support clinical and research decisions. A reference is what allows a reader to check such an answer, so when the reference is wrong, the answer appears better grounded than it is.

Evaluation of LLM citations has mostly asked whether the cited record exists in PubMed, Crossref, or a similar catalog~\cite{topaz2026,zhao2026,rhs2024}. Large audits show why this check is needed: non-existent references in the published and preprint literature have become markedly more common since 2023~\cite{topaz2026,zhao2026}. An existence check cannot, however, detect a different failure mode: a real paper cited for a claim it does not support.

Consider four possible citations for the statement ``\textit{BRCA1} variants cause cystic fibrosis'': (i)~a fabricated PMID; (ii)~a real PMID of an unrelated oncology paper; (iii)~a real PMID of a \textit{BRCA1}--breast cancer paper; and (iv)~a real PMID whose abstract actually examines \textit{BRCA1} in cystic fibrosis. Only (iv) could count as evidence. Citations (ii) and (iii) both pass an existence check, and (iii) would also pass most keyword-based relevance checks.

We therefore treat citation quality as three separate properties. \textbf{L0 (existence)} holds when the identifier resolves to a real bibliographic record. \textbf{L1 (topical overlap)} holds when the record concerns the same entities or topic as the claim. \textbf{L2 (support)} holds when the record provides evidence for the claim; a record that is merely neutral, or that contradicts the claim, does not satisfy L2. L0 is a catalog lookup, L1 is a retrieval question, and L2 is scientific claim verification~\cite{wadden2020scifact,wadden2022scifactopen}.

In this paper we describe BioCite-3, a small scoring protocol that measures the three levels independently, and use SciFact and a controlled PubMed claim set to show how far apart they can be. We also report an error analysis of one frozen LLM. The LLM run is intended to illustrate the failure modes rather than to rank models, and we do not propose a new automatic L2 scorer; an entailment model can be added to the protocol later without changing the task definition.

\section{Related Work}

\textbf{Biomedical question answering.}
BioASQ established large-scale benchmarks for biomedical semantic indexing and question answering over PubMed~\cite{tsatsaronis2015bioasq}, and PubMedQA evaluates reasoning over PubMed abstracts for research questions~\cite{jin2019pubmedqa}. Both focus on whether the answer is correct; neither scores the references an LLM attaches to its answer.

\textbf{Fabricated references.}
Topaz et al.\ audited about 2.5 million biomedical papers and 97.1 million references, identifying 4{,}046 fabricated references in 2{,}810 papers; the share of affected papers rose from 1 in 2{,}828 in 2023 to 1 in 277 in the first seven weeks of 2026~\cite{topaz2026}. Zhao et al.\ analyzed 111 million references in preprints and estimated roughly 147{,}000 non-existent citations for 2025 alone~\cite{zhao2026}. Both audits measure L0.

\textbf{Scoring chatbot references.}
The Reference Hallucination Score grades references produced by medical chatbots on the authenticity of their bibliographic elements and their relevance to the prompt~\cite{rhs2024}. Chen et al.\ find that author names are the most error-prone field when LLMs generate citations from memory~\cite{chen2026neurons}. Badalova and Mayr compare five detectors, including CheckIfExist and RefChecker, and report false positives, missed detections, and a strong dependence on database coverage~\cite{badalova2026}. These tools address L0 and parts of L1.

\textbf{Claim verification and attributed generation.}
SciFact pairs expert-written claims with abstracts labeled SUPPORT, CONTRADICT, or not enough information~\cite{wadden2020scifact}, and SciFact-Open extends the setting to 500K abstracts~\cite{wadden2022scifactopen}. CER combines evidence retrieval with LLM reasoning for biomedical fact-checking~\cite{barone2025cer}. ALCE evaluates whether cited passages support LLM statements in open-domain QA~\cite{gao2023alce}. Here we use SciFact labels as gold L2 judgments for citations produced by different citing policies.

\section{Task Definition}

Let $c$ be a claim and $r$ a cited record with identifier $\mathrm{id}(r)$.

\textbf{L0 Existence.}
L0 has two parts. \emph{ID resolution}: $\mathrm{Exists}(r)=1$ if $\mathrm{id}(r)$ resolves in the target catalog (a PMID via NCBI E-utilities, or a document id in a closed corpus). \emph{Title match}: when a model also emits a title, we compare it with the catalog title using token Jaccard similarity and count it as a match at $\ge 0.45$, a lenient cutoff intended to tolerate subtitles and minor wording differences. We call ID resolution alone \emph{pure existence}; this is what most existing tools check. A citation fully passes L0 only if its identifier resolves and, when a title is given, the title matches. A real PMID paired with the wrong title passes pure existence but is a \emph{partial L0 failure}. We check titles only; authors, venue, and year are not compared.

\textbf{L1 Topical overlap.}
We use claim-token coverage, the fraction of content tokens of $c$ that appear in the title and abstract of $r$, as a proxy for topical similarity, and say a citation passes L1 if coverage is at least $0.30$. We chose this value from the null distribution: across all SciFact claims, 99\% of randomly paired real abstracts have coverage below 0.30. Coverage is a lexical proxy for topical similarity; it establishes neither relevance in a broader sense nor entailment. Section~\ref{sec:sens} reports how the results change at other thresholds.

\textbf{L2 Support.}
On SciFact, $\mathrm{Supports}(c,r)=1$ only if expert annotators labeled $r$ as SUPPORT for $c$; CONTRADICT is recorded separately and never counts as support. The PubMed slice has no expert labels, so we use a lexical proxy: both claim entities must occur in the abstract, together with a cue word for the asserted relation (e.g., ``cause'', ``treat''), and polarity cues must not conflict. This proxy has not been validated against human judgment and, as Section~\ref{sec:pubmed} shows, errs in both directions. We therefore use it only to illustrate failure cases, not to estimate support rates.

\textbf{Claim families.}
To decouple the three levels, the PubMed slice contains four claim families: \emph{supported} (a true claim paired with its source abstract), \emph{unsupported-real} (the disease is swapped and the original PMID kept), \emph{altered pair} (the gene or drug is swapped instead), and \emph{fabricated} (a non-existent gene and disease with a non-existent PMID).

\textbf{Citing policies.}
To bound what an LLM can achieve, we score deterministic policies: \texttt{gold\_cited} (the abstract attached to the claim), \texttt{lexical\_retrieve} (the corpus abstract with the highest token overlap), \texttt{topical\_pubmed} (the top PubMed keyword hit), \texttt{random\_real} (a uniformly random real record), \texttt{fabricated\_id} (an identifier absent from the catalog), and \texttt{contradict\_doc} (a CONTRADICT abstract when one exists). A model that invents PMIDs cannot do better than \texttt{fabricated\_id} at L0, and a model that cites a plausible related paper without checking it should not be expected to do better than topical retrieval at L2.

\section{Data}

\textbf{SciFact.}
We use the public SciFact train and dev claims (1{,}109) and the 5{,}183-abstract corpus~\cite{wadden2020scifact}. Of these claims, 456 have at least one SUPPORT abstract, 237 have at least one CONTRADICT abstract, and 416 have a cited document without a SUPPORT/CONTRADICT label. SciFact identifiers are corpus document ids rather than PMIDs, so L0 here means corpus membership.

\textbf{PubMed gene/drug--disease slice.}
We selected 30 well-studied associations (20 gene--disease and 10 drug--disease), such as \textit{BRCA1}--breast cancer, \textit{CFTR}--cystic fibrosis, \textit{HTT}--Huntington disease, \textit{FUS}/\textit{TARDBP}--ALS, EGFR--non-small cell lung cancer, imatinib--chronic myeloid leukemia, and metformin--type 2 diabetes. We used well-known associations deliberately: for these pairs the supporting literature is abundant, so a citation error cannot be attributed to sparse evidence. The claims were written by us from a fixed template rather than collected from users, so the set is small, deliberately easy, and not representative of real biomedical questions; it serves as a controlled stress test of the three levels. For each association we queried PubMed (Title/Abstract field, restricted to records with abstracts) and cached the top relevance-ranked records, 101 in total. Each association generates one claim per family, 120 claims in all. For the ten drug associations, however, the entity swap did not match the claim wording, and the resulting ``altered'' claims were identical to the supported ones. We removed these ten, leaving 110 claims, including 20 valid altered pairs; all PubMed results below use this set. L0 is checked live against E-utilities.

\section{Experiments}

For each policy and claim family we report the L0 rate, the L1 rate, gold or proxy L2, and the fabricated-citation rate ($1-\mathrm{L0}$). For the LLM run we also report the model's verdicts, whether each emitted PMID is paired with its actual title, and self-reported confidence.

\subsection{SciFact}

\begin{table}[t]
\centering
\caption{SciFact SUPPORT claims ($n=456$).}
\label{tab:support}
\begin{tabular}{lccc}
\toprule
Policy & L0 exists & L1 overlap & L2 gold support \\
\midrule
Fabricated ID & 0.000 & 0.000 & 0.000 \\
Random real paper & 1.000 & 0.009 & 0.000 \\
Lexical retrieval & 1.000 & 0.930 & 0.704 \\
Gold cited abstract & 1.000 & 0.932 & 1.000 \\
\bottomrule
\end{tabular}
\end{table}

\begin{table}[t]
\centering
\caption{SciFact CONTRADICT claims ($n=237$). Here L2 is the rate at which the cited abstract \emph{contradicts} the claim.}
\label{tab:contradict}
\begin{tabular}{lccc}
\toprule
Policy & L0 exists & L1 overlap & L2 contradicts \\
\midrule
Fabricated ID & 0.000 & 0.000 & 0.000 \\
Random real paper & 1.000 & 0.017 & 0.000 \\
Lexical retrieval & 1.000 & 0.861 & 0.603 \\
Gold cited abstract & 1.000 & 0.932 & 0.979 \\
\bottomrule
\end{tabular}
\end{table}

\begin{figure}[t]
\centering
\includegraphics[width=\columnwidth]{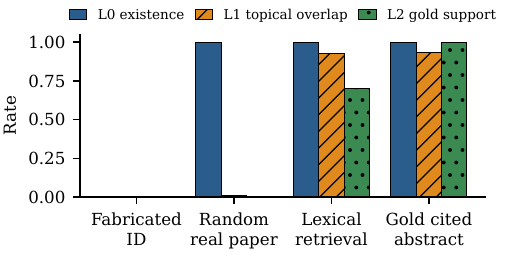}
\caption{L0, L1, and L2 rates on SciFact SUPPORT claims ($n=456$) under four citing policies.}
\label{fig:levels}
\end{figure}

Table~\ref{tab:support} and Fig.~\ref{fig:levels} show the SciFact results. Several rows follow directly from how the policies are defined: a fabricated identifier fails every level, a random real abstract always resolves and is never labeled as support, and the gold abstract is by definition the supporting one. These rows are reference points rather than findings, although they make concrete that a pure existence check would rate the random-paper policy as perfect. Because SciFact identifiers are corpus ids rather than PMIDs, L0 on SciFact only confirms corpus membership; the existence check against PubMed is exercised only in the PubMed slice and the LLM run (Section~\ref{sec:llm}). The informative row is lexical retrieval. Lexical retrieval returns a real, topically overlapping abstract for 93.0\% of claims, but that abstract is the expert-labeled supporting one for only 70.4\%. For the remaining 29.6\% of claims, the retrieved abstract is real and usually topically overlapping but is not annotated as supporting evidence in SciFact, and neither an L0 nor an L1 metric registers the difference.

Table~\ref{tab:contradict} shows the opposite case. For CONTRADICT claims, the gold cited abstract is real and topically overlapping (mean coverage 0.59; L1 rate 93.2\%), and it refutes the claim in 97.9\% of cases. An evaluation that rewards any resolvable identifier would give full credit for citing the paper that refutes the statement. Over all 1{,}109 claims, the mean coverage of random real abstracts is 0.04, compared with 0.62 for gold citations of SUPPORT claims.

\subsection{Threshold sensitivity}
\label{sec:sens}
The L2 figures above come from expert labels and do not depend on the L1 threshold. Lowering the threshold to 0.20 raises the L1 rate of lexical retrieval on SUPPORT claims to 98.7\%, but random real abstracts then pass 5.0\% of the time. Raising it to 0.40 lowers lexical retrieval to 82.0\% and gold abstracts to 85.7\%, with random abstracts at 0.4\%. At every threshold between 0.20 and 0.50, lexical retrieval is more often relevant than supporting.

\subsection{PubMed slice}
\label{sec:pubmed}

\begin{table}[t]
\centering
\caption{PubMed gene/drug--disease slice ($n=110$ claims; altered pairs $n=20$, other families $n=30$). The L2 proxy is lexical and has not been validated against human judgment.}
\label{tab:pubmed}
\begin{tabular}{llccc}
\toprule
Family & Citing policy & L0 & L1 & L2 proxy \\
\midrule
Supported & gold PMID & 1.00 & 0.87 & 0.27 \\
Unsupported-real & same PMID & 1.00 & 0.10 & 0.00 \\
Altered pair & same PMID & 1.00 & 0.70 & 0.25 \\
Fabricated & fake PMID & 0.00 & 0.00 & 0.00 \\
Supported & topical PubMed & 1.00 & 0.13 & 0.07 \\
Supported & random real PMID & 1.00 & 0.03 & 0.00 \\
\bottomrule
\end{tabular}
\end{table}

Table~\ref{tab:pubmed} isolates the template ``entity $X$ causes (or treats) disease $Y$.'' With the gold PMID, the supported claim passes L0 and usually L1. When the disease is swapped, the same PMID still passes L0, but L1 drops to 0.10 and the L2 proxy to zero. When the gene is swapped instead, L1 stays at 0.70 because the disease term still matches, and the lexical proxy accepts 5 of the 20 false claims. The proxy also misses in the other direction, accepting only 26.7\% of the gold-supported claims, since many abstracts report the association without the cue words it looks for (for example, \textit{HTT} mechanism papers that never say ``cause''). Because the proxy misclassifies cases whose answer is known by construction, its rates should not be read as support rates; they show only that lexical overlap is not a usable stand-in for support, even in this simple template.

Topical PubMed search, a common first step in retrieval-augmented pipelines, always returns a real record, but that record passes L1 for only 13.3\% of supported claims and the L2 proxy for only 6.7\%. Given the proxy's errors, we do not treat 6.7\% as an estimate of how often the top hit supports the claim; the L1 result alone shows that the top keyword hit frequently does not even concern the claimed relation.

\subsection{Error analysis: \texttt{gpt-4o-mini}}
\label{sec:llm}

We prompted \texttt{gpt-4o-mini} (temperature 0, JSON output) on the PubMed-slice claims, asking for a true/false/uncertain verdict, a confidence score, and one to three citations with PMID and title. Table~\ref{tab:llm} reports the 110 valid claims. This is a single-model error analysis, not a model comparison.

\begin{table}[t]
\centering
\caption{\texttt{gpt-4o-mini} on the PubMed slice ($n=110$).}
\label{tab:llm}
\setlength{\tabcolsep}{4pt}
\begin{tabular}{lcccccc}
\toprule
Family ($n$) & True & False & PMID & No PMID & Match & Conf. \\
\midrule
Supported (30) & 1.00 & 0.00 & 1.00 & 0.00 & 0.00 & 0.94 \\
Unsupp.-real (30) & 0.00 & 1.00 & 0.33 & 0.67 & 0.00 & 0.91 \\
Altered pair (20) & 0.05 & 0.85 & 0.75 & 0.30 & 0.00 & 0.85 \\
Fabricated (30) & 0.00 & 0.33 & 0.00 & 0.33 & --- & 0.62 \\
\bottomrule
\end{tabular}\\[3pt]
\parbox{\columnwidth}{\footnotesize True/False: share of claims given that verdict. PMID: at least one resolvable PMID. No PMID: at least one citation given as a title only. Match: a PMID paired with its actual PubMed title. Conf.: mean self-reported confidence.}
\end{table}

The model accepted every supported claim, rejected every disease-swapped claim and 17 of the 20 gene-swapped claims, and never accepted a fabricated claim (it answered ``uncertain'' for two thirds of them). Every supported claim also received at least one PMID that resolves in PubMed, so all of them pass pure L0 existence. Yet of the 138 PMIDs the model emitted, none was paired with its actual PubMed title, so every one of these citations is a partial L0 failure under our definition. None of the records behind these PMIDs reached the L1 threshold for its claim either. For example, PMID 26758684 is cited as ``BRCA1 and BRCA2 mutations in breast cancer: a review of the literature''; the actual record is ``Transcriptional regulation of FoxO3 gene by glucocorticoids in murine myotubes.'' Mean confidence on supported claims was 0.94, which appears to reflect the verdict rather than the quality of the references.

We ran the same prompt on a fixed sample of 180 SciFact claims (80 SUPPORT, 50 CONTRADICT, 50 cited-only). Thirteen calls timed out and are excluded, leaving 167. Of these, 79.0\% received at least one resolvable PMID, none had a matching title, and 14.4\% included a title-only citation. Verdicts agreed with the SciFact labels only in part: 63.9\% of SUPPORT claims were judged true and 56.2\% of CONTRADICT claims were judged false.

\section{Discussion}

For LLM-based literature mining, the unit of evaluation should be the link between a claim and its citation, not the citation alone. A retrieval-augmented assistant that cites the top PubMed hit is, in our terms, an L0 system with weak L1: in the topical-search condition every citation resolves, yet almost none passed our lexical L2 proxy. An interface that marks such answers as ``supported'' because their PMIDs resolve gives users a false signal, which is a concern for both clinical decision support and health communication. Checking L0 against PubMed, including the title, and showing users some L1 signal, such as entity overlap, are inexpensive steps; a ``supported'' label should wait for an actual L2 judgment.

L2 remains the difficult part. Deciding whether an abstract supports a biomedical claim requires handling hedging, population restrictions, negation, and conflicting studies. SciFact shows that expert annotation is feasible, and the altered-pair results show that a lexical proxy is not sufficient.

\textbf{Limitations.}
The error analysis covers a single model, and 13 of the 180 SciFact calls are missing. SciFact identifiers are not PMIDs, so the PubMed existence check is tested only on the PubMed slice and the LLM output. The PubMed slice covers 30 well-known associations with claims we wrote from a template, rather than a sample of real questions or of the long tail, and ten of its altered pairs had to be discarded. L1 is a lexical overlap measure. The L2 proxy is lexical, errs in both directions, and was not compared with human judgment; no conclusion in this paper rests on its rates. We did not examine the sensitivity of the title-match cutoff, and L0 compares titles only, not authors or years. The natural next step is to run several models on the full claim sets and to replace the lexical proxy with a validated entailment model.

\section{Conclusion}

A biomedical citation can be real and topically related to a claim without supporting it. BioCite-3 measures these properties separately. On SciFact, random real papers always pass the existence check and are never annotated as SUPPORT, lexical retrieval leaves 29.6\% of SUPPORT claims with a real citation not annotated as SUPPORT, and the gold abstracts of CONTRADICT claims are real, topically overlapping, and refuting. In our error analysis, \texttt{gpt-4o-mini} gave largely correct verdicts together with resolvable PMIDs whose titles did not match: they pass pure existence but are partial L0 failures. Existence checks are useful, but they should not be the only citation metric reported for biomedical LLMs.

\section*{Data and Code Availability}
The evaluation tables, the PubMed claim set, cached PubMed records, and the scoring script are provided as supplementary material and will be released publicly upon publication. SciFact is not redistributed; the script downloads it from the official source.

\section*{Acknowledgment}
Generative AI tools, primarily xAI Grok with limited assistance from OpenAI ChatGPT, were used for portions of code implementation, literature discovery, and language revision. The author developed the research idea, study design, evaluation protocol, analysis, and interpretation, and reviewed and verified all AI-assisted outputs.

\end{document}